\documentclass[twocolumn,preprintnumbers,amsmath,amssymb]{revtex4}
\usepackage[T1]{fontenc}
\usepackage{graphicx}
\usepackage{mathtools}
\usepackage{amssymb}
\usepackage{amsthm}
\usepackage{thmtools}
\usepackage{xcolor}
\usepackage{nameref}
\usepackage{hyperref}
\usepackage{amsmath}
\usepackage{extarrows}
\usepackage[ruled]{algorithm2e}
\usepackage{graphicx}% Include figure files
\usepackage{dcolumn}% Align table columns on decimal point
\usepackage{bm}% bold math
\usepackage[all]{xy}
\usepackage{indentfirst}
\usepackage{multirow}
\usepackage{mathrsfs}
\usepackage{bbm}
\usepackage{euscript}
\usepackage{braket}
\usepackage{float}
\usepackage{amssymb}

\usepackage{extarrows}
\usepackage{bbm}
\usepackage[ruled]{algorithm2e}
\usepackage{graphicx}
\usepackage{epstopdf}% Include figure files
\usepackage{dcolumn}% Align table columns on decimal point
\usepackage{bm}% bold math
\usepackage[all]{xy}
\usepackage{indentfirst}
\usepackage{multirow}
\usepackage{mathrsfs}
\usepackage{euscript}
\usepackage{amssymb}
\usepackage{appendix}
\usepackage{color,xcolor}

\usepackage{graphicx}
\usepackage[caption=false]{subfig}  % 关键：caption=false 避免冲突

\theoremstyle{plain}

\newtheorem{theorem}{Theorem}
\newtheorem{definition}{Definition}
\newtheorem{proposition}{Proposition}
\newtheorem{lemma}{Lemma}

\newtheorem{property}{Property}  % [section] 表示按节编号

\begin{document}

	\title{Quantifying Entanglement Structure via Schmidt Uniformity: A Gini-Based Approach }
    \author{Xue Yang$^1$, Yun-Tong Xu$^1$, Shao-Ming Fei$^2$, Ming-Xing Luo$^1$}

\affiliation{1. The School of Information Science and Technology, Southwest Jiaotong University, Chengdu 610031, China.\\
2.School of Mathematical Sciences, Capital Normal University, Beijing 100048, China.}

\begin{abstract}
Entanglement measures based solely on the von Neumann entropy, as well as certain existing concurrence-type entanglement quantifiers, may diverge or saturate asymptotically with the increasing local dimension, while also failing to distinguish states with identical entropy but different Schmidt spectral distributions. To address this limitation, we introduce a new entanglement measure, the Gini-Uniformity entanglement, constructed from the Schmidt coefficients of bipartite pure states. We verify that it satisfies all the axioms of a legitimate entanglement measure and quantifies the uniformity of the Schmidt spectrum. We further derive an analytical lower bound for the Gini-Uniformity entanglement based on the positive partial transpose and realignment criteria. Moreover, we establish monogamy relations for the Gini-Uniformity entanglement, showing the distinct features from that of known entanglement measures. We present a many-body entanglement indicator from Gini-Uniformity entanglement, which detects the genuine tripartite entanglement even when the conventional tangle fails. 
\end{abstract}
\maketitle

\section{Introduction}

As an important resource in quantum information science, quantum entanglement \cite{Horodecki2009} is a distinctive kind of quantum correlation that plays a key role in various quantum tasks including quantum teleportation \cite{Bennett1993}, quantum key distribution \cite{Scarani2009} and quantum dense coding \cite{Mattle1996}. Efficient quantification of entanglement and characterization of its distribution are fundamental problems in the theory of quantum entanglement.

Bipartite entanglement has been quantified using measures that take the full Schmidt spectrum into a single scalar quantity. One example is the entanglement of formation \cite{Bennett1996}, defined as the von Neumann entropy of the reduced density matrix, which characterizes the total uncertainty associated with entanglement. Another is the concurrence \cite{Wootters1997,Wootters2001} which offers a more computationally tractable alternative with an operational meanings. Other generalizations include R\'{e}nyi entropy entanglement \cite{renyi1,renyi2,renyi3}, Tsallis entropy entanglement \cite{Tsa2}, and Unified entropy entanglement \cite{unifiedentropy}. More recently, entanglement has been quantified via explicit measures built from the complete information of reduced states \cite{Jin2023}. This line of researches was first formulated axiomatically through entanglement-measure vectors \cite{yang2025}. Subsequently, the $G_q$-concurrence \cite{Gq} and $G_w$-concurrence \cite{Gw} are introduced as parameterized families of entanglement measures to address the limitations of entanglement detection.

An $n$-partite pure state is said to possess genuine multipartite entanglement (GME) if it cannot be factorized across any bipartitions. Since various physically relevant systems naturally exhibit multipartite entanglement, its characterization is essential for understanding the fundamental aspects of many-body systems. So far, some GME quantifiers for $n$-partite systems have been defined based on bipartite entanglement measures \cite{MOE,MaZ2011,Puliyil2022,Sun2024,GUO2022,Liang2026}. Distinct from these constructions, Basak et al. introduced latent entropy, a reflected-entropy-based GME measure valid for finite- and infinite-dimensional pure states\cite{Basak2026}. Although these measures successfully characterize the magnitude of entanglement from different perspectives, they provide limited insight into the fine distribution of Schmidt coefficients.

In a multipartite system, if two subsystems are maximally entangled, then neither of them can share entanglement with any part of the rest systems. This restriction on the entanglement shareability among multipartite systems is known as the monogamy of entanglement (MOE) \cite{MOE,Zong2022}. Entanglement monogamy relations play important roles in quantum information theory \cite{Seevinck2010}, condensed-matter physics \cite{Ma2011} and black-hole physics \cite{Verlinde2013}. However, such monogamy relations are not always satisfied by given entanglement measures. It has been demonstrated that various entanglement measures such as concurrence, entanglement of formation, $G_q$-concurrence and $G_w$-concurrence themselves fail to satisfy the monogamy of entanglement, but their certain powers satisfy \cite{Bennett1996,Wootters1997,Gq,Gw}. The R\'{e}nyi-$\alpha$ entropy, Tsallis-$q$ entropy and Unified entropy entanglement satisfy the monogamy relations inherently only within specific parameter ranges \cite{renyi1,renyi2,renyi3,Tsa2,unifiedentropy}. Therefore, to capture the entanglement structural information distinct from the aforementioned measures, we introduce the Gini-Uniformity 
entanglement (GUE) \(\mathcal{E_G}\), inspired by the classical Gini coefficient's sensitivity to distribution uniformity \cite{Gini}.

This paper is organized as follows. In Sec.~\ref{sec2a}, we define the Gini-Uniformity entanglement for bipartite states and verify its legitimacy as an entanglement measure. We discuss its advantages over existing measures and derive its analytical relation to concurrence for two-qubit states. In Sec.~\ref{lower}, we establish an operational lower bound for the Gini-Uniformity entanglement in terms of positive partial transpose (PPT) and realignment criteria, and demonstrate the tightness of this bound for Bell-diagonal states and noisy Bell states. In Sec.~\ref{Moe}, we investigate the monogamy of \(\mathcal{E_G}\) and build many-body entanglement indicators based on the monogamy constraints. We show that these indicators detect genuine tripartite entanglement even when the tangle vanishes, a fact that is different from that of concurrence.

\section{Characterizing entanglement structure with the Gini-Uniformity Entanglement}

In this section, we introduce a new entanglement measure named Gini-Uniformity entanglement for quantifying entanglement structure. 

\subsection{Gini-Uniformity Entanglement}
\label{sec2a}

A bipartite pure state $|\phi\rangle_{AB}$ in Hilbert space $\mathcal{H}_A\otimes\mathcal{H}_B$ 
with $\dim\mathcal{H}_A=d_A$ and $\dim\mathcal{H}_B=d_B$, admits the Schmidt decomposition
	\begin{equation}
		|\phi\rangle_{AB} = \sum_{i=1}^{d} \sqrt{\lambda_i} |i_A\rangle |i_B\rangle
	\end{equation}
    with \(d=\min\{d_A,d_B\}\). Here, $\{\lambda_i\}$ are the \emph{Schmidt coefficients} satisfying $\lambda_i \geq0$ and $\sum_{i=1}^{d} \lambda_i = 1$, $\{|i_A\rangle\}$ and $\{|i_B\rangle\}$ are orthonormal bases in $\mathcal{H}_A$ and $\mathcal{H}_B$, respectively. The reduced density matrix of the subsystem $A$ is $\rho_A = \mathrm{Tr}_B(|\phi\rangle_{AB}\langle\phi|) = \sum_{i=1}^{d} \lambda_i |i_A\rangle\langle i_A|$, whose eigenvalues coincide with  $\lambda_i$.

For a given probability distribution $\vec{\boldsymbol{\lambda}}=(\lambda_1,\lambda_2,\dots,\lambda_d)$, an algebraic expression for the Gini coefficient \cite{Gini1921,Vourdas2020} reads, $\frac{1}{d}\sum_{1\le i<j\le d}|\lambda_i-\lambda_j|$, which quantifies the inequality of the distribution. We introduce a new entanglement monotone based on the Gini coefficient below.

\begin{definition}
For any pure state $|\phi\rangle_{AB}\in\mathcal{H}_A\otimes\mathcal{H}_B$, the Gini-Uniformity entanglement is defined as
\begin{equation}
\mathcal{E_G}(|\phi\rangle_{AB})
\equiv\mathcal{G}(\rho_A)=1-\frac{1}{d-1}\sum_{1\le i<j\le d}\big|\lambda_i(\rho_A)-\lambda_j(\rho_A)\big|,
\end{equation}
where $\{\lambda_1(\rho_A),\lambda_2(\rho_A),\dots,\lambda_d(\rho_A)\}$ are the eigenvalues of $\rho_A$ (the Schmidt coefficients of $|\phi\rangle_{AB}$).
The Gini-Uniformity entanglement of any mixed state $\rho_{AB}$ is defined via the convex-roof construction:
\begin{equation}
\mathcal{E_G}(\rho_{AB}) = \min_{\{p_i, |\phi_i\rangle\}} \sum_i p_i\, \mathcal{E_G}(|\phi_i\rangle),
\label{ega}
\end{equation}
where the minimum is taken over all pure-state ensemble decompositions $\rho_{AB}=\sum_i p_i |\phi_i\rangle\langle\phi_i|$ with $p_i\ge0$ and $\sum_i p_i=1$.
\end{definition}

We remark that the Gini-Uniformity entanglement is defined for bipartite systems with  \(d=\min\{d_A,d_B\}\). \(\mathcal{E_G}\) is normalized to \([0,1]\) for given dimension $d$, a $d$-dependent normalization similar to the I-concurrence \cite{Rungta2001}. A larger value of \(\mathcal{E_G}\) indicates a more uniform Schmidt spectrum for a fixed $d$. \(\mathcal{E_G}\) vanishes for separable states and attains one for maximally entangled states.
For bipartite systems with $d_A\neq d_B$, a natural extension is to take $d=\min\{d_A,d_B\}$, which would introduce embedding dependence: the value of the Gini-Uniformity entanglement
may change when the larger subsystem tending to higher dimension.
	
A valid entanglement measure should satisfy several fundamental axioms \cite{Vedral1997,Vedral1998,Horodecki2009} such as non-negativity, monotonicity under local operations and classical communication (LOCC), convex and non-increasing on average under LOCC, so as to establish an entanglement monotone \cite{Vidal2000}. Any bipartite entanglement monotone constructed via the convex roof extension corresponds to a concave function on the reduced pure states. For any entanglement measure $\mathcal{E}$, if the reduced function $\mathcal{G}(\rho_A) = \mathcal{E}(|\psi\rangle_{AB}\langle\psi|)$ is invariant under local unitary transformations and concave, then the convex roof extension of $\mathcal{E}$ is an entanglement monotone. We next prove that the Gini-Uniformity entanglement fulfills all of these requirements as a reasonable entanglement monotone.

\begin{lemma} $\mathcal{G}$ is concave, i.e.,
$\mathcal{G}\!\left(t\rho+(1-t)\sigma\right)\ge
t\mathcal{G}(\rho)
+(1-t)\mathcal{G}(\sigma)$
for any density operators $\rho,\sigma$ and $t\in[0,1]$.
\end{lemma}

\begin{proof}
For each density operator, we arrange its eigenvalues in nonincreasing order,
$\lambda_{1}(\rho)\ge \lambda_{2}(\rho)\ge\cdots\ge\lambda_{d}(\rho)\ge0$ so that
$\left|\lambda_i(\rho)-\lambda_j(\rho)\right|=\lambda_i(\rho)-\lambda_j(\rho)$ for $i<j$.
Define $D_\mathcal{G}(\rho)=\sum_{i<j}\left|\lambda_i(\rho)-\lambda_j(\rho)\right|$. Then
\begin{eqnarray}
D_\mathcal{G}(\rho)&= &\nonumber\sum_{i<j} (\lambda_i(\rho) - \lambda_j(\rho))\\
		\nonumber&=& \sum_{i=1}^{d} \lambda_i(\rho)(d - 2i + 1)\\
	\nonumber&=&\sum^d_{i=1} d\lambda_i(\rho)-2\sum^d_{i=1}i\lambda_i(\rho)+\sum^d_{i=1} \lambda_i(\rho)\\
    &=&\sum_{i=1}^{d}(d+1-2i)\lambda_i(\rho).
    \label{concave1}
\end{eqnarray}
For $k=1,\ldots,d-1$, denote
$S_k(\rho)=\sum_{i=1}^{k}\lambda_i(\rho)$.
A direct calculation yields
\begin{eqnarray}
\sum_{k=1}^{d-1}S_k(\rho)=\sum_{i=1}^{d-1}(d-i)\lambda_i(\rho).
\end{eqnarray}
Since $\sum_{i=1}^{d}\lambda_i(\rho)=1$, we obtain

\begin{eqnarray}
2\sum_{k=1}^{d-1}S_k(\rho)-(d-1)
&=&
2\sum_{i=1}^{d-1}(d-i)\lambda_i(\rho)
-(d-1)\sum_{i=1}^{d}\lambda_i(\rho)\nonumber\\
&=&
\sum_{i=1}^{d}(d+1-2i)\lambda_i(\rho).
\end{eqnarray}

Therefore, we get
\begin{eqnarray}
D_{\mathcal G}(\rho)=2\sum_{k=1}^{d-1}S_k(\rho)-(d-1).
\end{eqnarray}
By the Ky Fan maximum principle \cite{ML1992}, we have
\begin{eqnarray}
S_k(\rho)
=
\max_{\substack{P=P^\dagger=P^2\\
\operatorname{rank}(P)=k}}
\operatorname{Tr}(P\rho).
\end{eqnarray}
Consequently, we get
\begin{eqnarray}
S_k\!\left(t\rho+(1-t)\sigma\right)
&=&
\max_{P}
\operatorname{Tr}\left[P\left(t\rho+(1-t)\sigma\right)\right]
\nonumber\\
&\le&
t\max_{P}\operatorname{Tr}(P\rho)
+
(1-t)\max_{P}\operatorname{Tr}(P\sigma)
\nonumber\\
&=&
tS_k(\rho)+(1-t)S_k(\sigma),
\end{eqnarray}
where the inequality follows from the subadditivity of the maximum. Thus, each $S_k$ is convex, and hence $D_{\mathcal G}$ is convex as a positive linear combination of convex functions.
Finally, since $\mathcal{G}(\rho)=1-\frac{D_{\mathcal G}(\rho)}{d-1}$ is an affine decreasing transformation of the convex function $D_{\mathcal G}$, it is concave.
\end{proof}

In fact,  we  show that $\mathcal{E_G}$ is monotonically non-increasing under LOCC for pure states(see Appendix \ref{schurconcave}), we now extend this property to the mixed-state scenario. A key step in this generalization is to prove that $\mathcal{E_G}$ is concave with respect to density operators, which ensures its compatibility with convex combination of mixed states. 

\begin{theorem}For any bipartite state $\rho_{AB}$, the Gini-uniformity entanglement $\mathcal{E_G}$ is an entanglement monotone, namely,
$\mathcal{E_G}(\rho_{AB}) \geqslant \sum_i p_i \mathcal{E_G}(\sigma_i)$,
where the ensemble $\{p_i, \sigma_i\}$ is generated by the LOCC map $\Lambda_{\text{LOCC}}$ on $\rho_{AB}$. Therefore, the Gini-Uniformity entanglement $\mathcal{E_G}$ defined in (\ref{ega})
is a well defined measure of entanglement.
\end{theorem}

\begin{proof}
An entanglement quantifier $\mathcal{E_G}$ obeys strong LOCC monotonicity if it fulfills the following two conditions \cite{Vidal2000}: $\mathcal{G}(U\rho_A U^\dagger) = \mathcal{G}(\rho_A)$ for any local unitary $U$ and $\mathcal{G}$ is a concave function, where $\mathcal{E_G}(|\phi\rangle_{AB}) = \mathcal{G}(\rho_A)$ and $\rho_A = \mathrm{Tr}_B(|\phi\rangle\langle\phi|)$
for pure states $|\phi\rangle$, and for mixed states via convex-roof extension.
The function $\mathcal{G}$ is manifestly invariant under local unitary transformations.
Furthermore, the non-negativity of the Gini-Uniformity entanglement $\mathcal{E_G}(\rho_{AB})$ is proven in Appendix \ref{non}. Combining these results with Lemma 1, we conclude that $\mathcal{E_G}(\rho_{AB}) \geqslant \sum_i p_i \mathcal{E_G}(\sigma_i)$ and $\mathcal{E_G}$ is a bona fide measure of entanglement.
\end{proof} 

The proposed Gini-uniformity entanglement quantifier not only serves as a bipartite entanglement measure but also quantifies the uniformity of the underlying Schmidt spectrum. To illustrate this feature, we present the following example.

\begin{figure}[h]
\centering
\includegraphics[width=1.0\columnwidth]{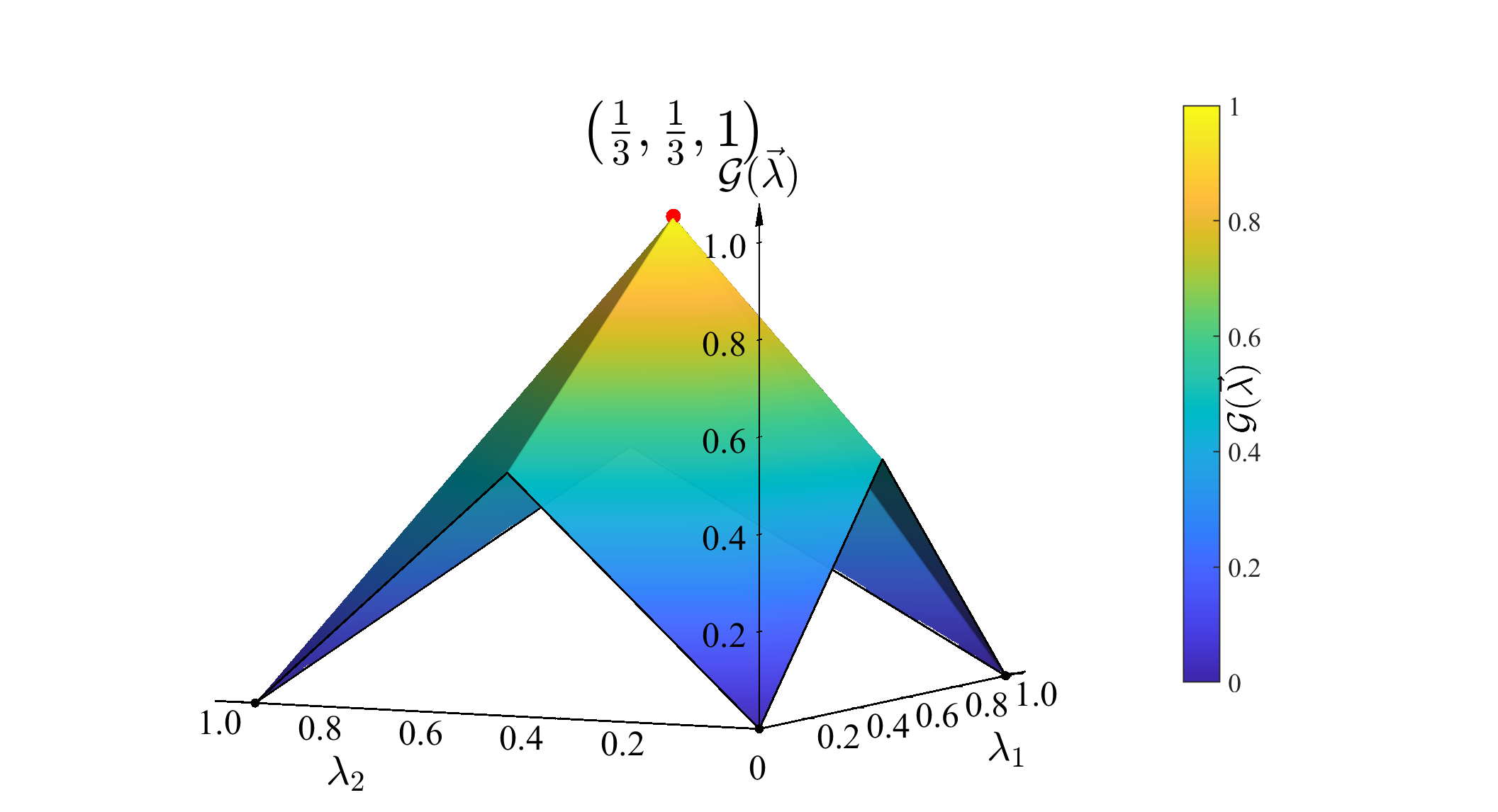}
\caption{Surface of the Gini-uniformity function $\mathcal{G}(\vec{\boldsymbol{\lambda}})$ on the 2-simplex of Schmidt probabilities for a two-qutrit system. The maximum $\mathcal{E_G}=1$ is attained at $\vec{\boldsymbol{\lambda}}=(1/3,1/3,1/3)$ for the maximally entangled state, and $\mathcal{E_G}=0$ at the simplex vertices for separable states.}
\label{advantage0}
\end{figure}

\textbf{Example 1.} 
Consider a two-qutrit pure state with Schmidt vector $\vec{\boldsymbol{\lambda}}=(\lambda_1,\lambda_2,\lambda_3)$. The Gini-uniformity function $\mathcal{G}(\vec{\boldsymbol{\lambda}})$ is visualized in Fig. \ref{advantage0}.
When $\vec{\boldsymbol{\lambda}}=(1/3,1/3,1/3)$, the Schmidt spectrum is perfectly uniform, corresponding to the two-qutrit maximally entangled state $|\Phi^+\rangle=\frac{1}{\sqrt{3}}(|00\rangle+|11\rangle+|22\rangle)$ with $\mathcal{E_G}=1$.
At the three vertices of the simplex, one Schmidt probability is equal to 1 while the remaining two vanish, One has $\mathcal{E_G}=0$ and the state becomes separable product states.

Next, we show the distinctive merits of the Gini-Uniformity entanglement relative to other existing entanglement measures. We illustrate the local normalization property of $\mathcal{E_G}$ by examining maximally entangled states in different dimensions.

\begin{figure}[h]
	\centering
	\includegraphics[width=1.0\columnwidth]{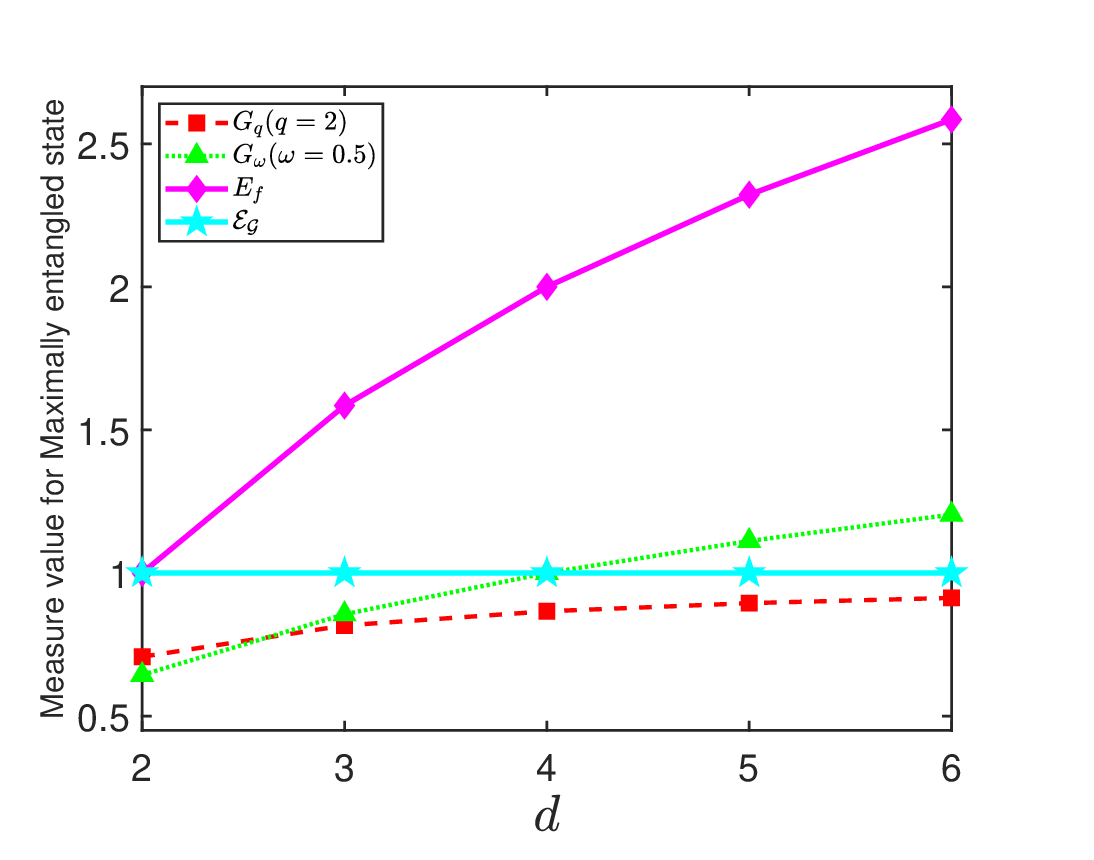}
	\caption{Comparison of entanglement measures for maximally entangled states across dimensions $d=2$ to 6.}
    \label{advantage1}
 \end{figure}

\textbf{Example 2.}
Consider the maximally entangled state $|\phi\rangle_{AB} = \frac{1}{\sqrt{d}}\sum_{i=1}^{d} |ii\rangle_{AB}$. For this state, the Gini-Uniformity entanglement reaches its maximum $\mathcal{E_G}(|\phi\rangle_{AB}) = 1$, while the entanglement of formation \cite{Bennett1996} reads $E_f(|\phi\rangle_{AB}) = -\mathrm{tr}(\rho_{A}\log_2\rho_{A}) = \log_2 d$.
The $G_{\omega}$-concurrence \cite{Gw} and $G_q$-concurrence \cite{Gq} are given by
\begin{equation}
G_{\omega}(|\phi\rangle_{AB}) = \left[\mathrm{tr}(\rho_{A}^{\omega}) - 1\right]^{\omega} = \left[\frac{1}{d^{\omega-1}} - 1\right]^{\omega},~~ 0 < \omega \leq 1,
\end{equation}
\begin{equation}
G_q(|\phi\rangle_{AB}) = \left[1 - \mathrm{tr}(\rho_A^q)\right]^{\frac{1}{q}} = \left[1 - \frac{1}{d^{q-1}}\right]^{\frac{1}{q}},~~ q > 1.
\end{equation}
It is seen that the entanglement of formation $E_f$ grows unboundedly with $d$. The $G_q$-concurrence asymptotically approaches $1$ as $d\to\infty$ and remains strictly smaller than $1$ for any finite $d$. In contrast, $G_\omega$ ($0<\omega<1$) diverges in the large-$d$ limit, see Fig. \ref{advantage1} for $G_{0.5}>1$ at $d=6$.

As shown in Fig. \ref{advantage1}, $\mathcal{E_G}$ is a well-normalized entanglement measure and serves as a normalized relative indicator of Schmidt-spectrum uniformity: the maximally entangled state achieves $\mathcal{E_G}=1$. It attains its upper bound for finite $d$ with no divergence and large-$d$ asymptotics. This feature facilitates the evaluation of how close a given state is to the most uniform spectral distribution within fixed dimension.

Furthermore, let us consider a \(4\otimes 4\) pure bipartite state \(|\Phi\rangle_{AB}\) with fixed  
\(S(\rho_A)=1.4\), namely, with fixed entanglement of formation. For this fixed entanglement of formation, \(\mathcal{E_G}\) exhibits distinctive discriminatory power for fine structural features of the Schmidt-coefficient distributions, in contrast to \(G_q\)-concurrence and \(G_\omega\)-concurrence \cite{Gq,Gw}. In Fig. 3(a), \(G_{\omega=0.8}\) varies within a narrow interval (\(0.293\)–\(0.316\)), while \(\mathcal{E_G}\) spans a much broader range (\(0.342\)–\(0.458\)).
This illustrates that the same value of \(G_{\omega=0.8}\) corresponds to substantially different spectral configurations. Fig. 3(b) illustrates this contrast explicitly: \(G_{q=5}\) is confined to a narrow band from \(0.966\) to \(0.994\), while \(\mathcal{E_G}\) exhibits a much broader dynamic range and resolves differences among these Schmidt spectra. Hence, the Gini-Uniformity entanglement captures finer structural features of the Schmidt spectra that are poorly resolved by \(G_q\)-concurrence and \(G_\omega\)-concurrence, even for states with identical entanglement of formation.
\begin{figure}[h]
\centering
\includegraphics[width=1.0\columnwidth]{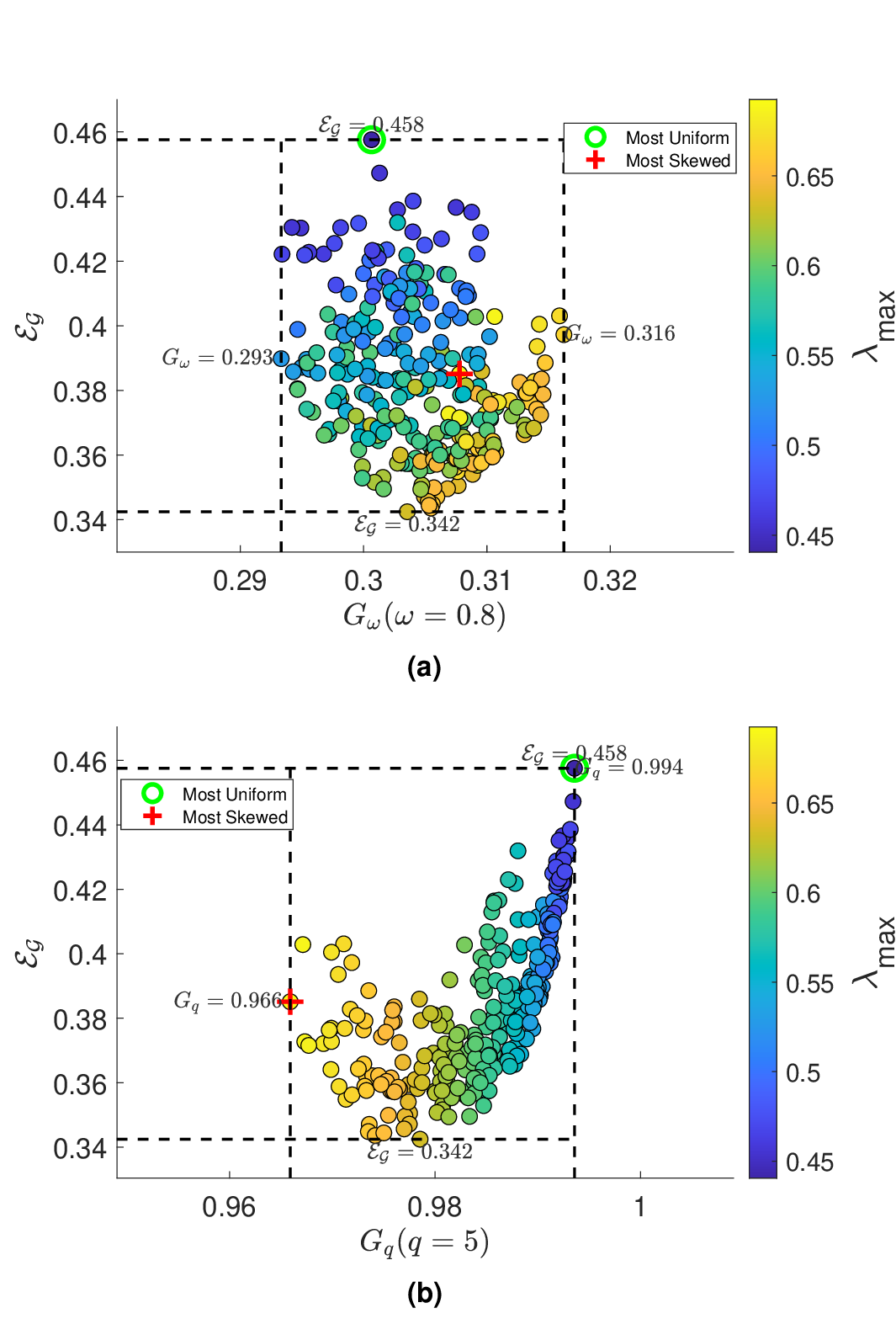}
\caption{Gini-Uniformity entanglement resolves fine structural differences of Schmidt spectra that are poorly discriminated by moment-based \(G_{q/\omega}\)-concurrence, with \(\lambda_{\max}=\max\{\lambda_i\}\) denoting the largest Schmidt coefficient. (a) \(\mathcal{E_G}\) versus \(G_{\omega=0.8}\)-concurrence. (b) \(\mathcal{E_G}\) versus \(G_{q=5}\)-concurrence. The color encodes the value of \(\lambda_{\max}\).}
\label{advantage2}
\end{figure}

These entanglement measures capture distinct facets of entanglement: the values of \(\mathcal{E_G}\), \(G_q\), \(G_\omega\), and the entanglement of formation do not uniquely determine one another. While \(G_q\) and \(G_\omega\) are constructed from a single spectral moment \(\mathrm{tr}(\lambda^q)\) or \(\mathrm{tr}(\lambda^\omega)\), the entanglement of formation relies on the von Neumann entropy of the reduced state, and \(\mathcal{E_G}\) directly quantifies spectral uniformity. For pure states, \(\mathcal{E_G}\) can discriminate certain spectra with identical von Neumann entropy but different coefficient distributions, offering complementary spectral information unavailable from the reduced-state entropy alone.

 Next we present an analytical relation between \(\mathcal{E_G}\) and concurrence. Let 
$|\phi\rangle_{AB}$ be a pure state in $\mathcal{H}^2 \otimes \mathcal{H}^d $ ($ d \ge 2 $), with Schmidt decomposition $ |\phi\rangle_{AB} = \sum_{i=1}^2 \sqrt{\lambda_i} |ii\rangle_{AB} $). Its Gini-Uniformity entanglement is given by	
\begin{eqnarray}
\mathcal{E_G}(|\phi\rangle_{AB})=1 -(\lambda_1 - \lambda_2)=2\lambda_2,
\end{eqnarray}
while its concurrence is given by \cite{Wootters2001}
	\begin{eqnarray}
	C(|\phi\rangle_{AB})=2\sqrt{\lambda_1\lambda_2}.
	\end{eqnarray}
It is easy to obtain that for any $2\otimes d $ pure state,
\begin{eqnarray}
\mathcal{E_G}(|\phi\rangle_{AB}) = h\big[C(|\phi\rangle_{AB})\big],
\label{EG}
\end{eqnarray}
where $h(x)=1-\sqrt{1-x^2}$ for $0\leq x\leq 1$. Moreover, $\mathcal{E_G}$ is a monotonically increasing and convex function of the concurrence $C$ for any two-qubit mixed states.
We have the following general conclusion.

\begin{theorem}    
  For any two-qubit mixed state $\rho_{AB}$, we have 
   \begin{eqnarray}
    \mathcal{E_G}(\rho_{AB})=h[C(\rho_{AB})].
    \label{GC1} 
\end{eqnarray}
\end{theorem}

\begin{proof}
Let $\{p_i, |\phi_i\rangle\}$ be the optimal pure state decomposition of $\mathcal{E_G}(\rho_{AB})$
for a two-qubit mixed state $\rho_{AB}$. We have
	\begin{eqnarray}
		\nonumber \mathcal{E_G}(\rho_{AB}) &= &\sum_i p_i \mathcal{E_G}(|\phi_i\rangle) \\
		\nonumber &=&\sum_i p_i h\left[C(|\phi_i\rangle)\right] \\
		\nonumber &\ge&h\left[\sum_i p_i C(|\phi_i\rangle)\right] \\
		&\ge&h\left[C(\rho_{AB})\right],
	\end{eqnarray}
where the first inequality is due to the convexity of $h(x)$ and the second inequality follows from the monotonicity of $h(x)$.
	
Note that there exists an optimal pure state decomposition $ \{p_i, |\phi_i\rangle\} $ for any two-qubit mixed state $ \rho_{AB} $ such that the concurrence of each pure state is equal. Therefore,
\begin{eqnarray}
\nonumber h\left[C(\rho_{AB})\right] &=& h\left[\sum_i p_i C(|\phi_i\rangle)\right] \\
\nonumber&=& \sum_i p_i h\left[C(|\phi_i\rangle)\right] \\
\nonumber&=& \sum_i p_i \mathcal{E_G}(|\phi_i\rangle) \\
&\ge& \mathcal{E_G}(\rho_{AB}),
\end{eqnarray}
where the inequality is from the definition of $\mathcal{E_G}$. The above two inequalities together complete the proof.
\end{proof}

For pure bipartite states of Schmidt rank two, our Gini‑Uniformity entanglement yields $\mathcal{E_G}=2\lambda_{\min}=2(1-\lambda_{\max})$,
where $\lambda_{\max}$ and $\lambda_{\min}$ denote the maximal and minimal Schmidt eigenvalues, respectively. In this case, our measure reduces to a constant‑scaled version of the geometric measure of entanglement~\cite{Wei2003Geometric}.
For two‑qubit mixed states, the scaling survives convex‑roof extension, and our analytical formula recovers the Eq.~(45) in Ref.~\cite{Wei2003Geometric} up to a constant prefactor. Notably, for pure bipartite states with Schmidt rank two, $\mathcal{E_G}$ admits a clear operational meaning: it equals the optimal probability of converting such a state into a Bell state via LOCC~\cite{Vidal1999}.

\section{Lower bound on the Gini-Uniformity entanglement}
\label{lower}

In the following, we present an operational method to derive lower bounds on the Gini-Uniformity entanglement for arbitrary bipartite quantum states. This bound reveals a quantitative connection among the Gini-Uniformity entanglement, the PPT and the realignment separability criteria.

\begin{theorem}
For any $d_A\otimes d_B$ state $\rho\in\mathcal{H}_A \otimes \mathcal{H}_B$, the Gini-Uniformity entanglement satisfies
\begin{eqnarray}\label{th3}
	\mathcal{E_G}(\rho) \geq 1-\sqrt{1-\left[\frac{\max\left\{\|\rho^{T_A}\|_1,\|R(\rho)\|_1\right\}-1}{d-1}\right]^2}
\end{eqnarray}
with  \(d=\min\{d_A,d_B\}\), where $\rho^{T_A}$ is the partial transpose of $\rho$ with respect to the subsystem $A$, $R(\rho)$ is the realigned matrix of $\rho$, and $\|\cdot\|_1$ denotes the trace norm.
\end{theorem}

\begin{proof}
Consider first a pure bipartite state $|\phi\rangle\in\mathcal{H}_A\otimes\mathcal{H}_B$ in Schmidt decomposition,
$|\phi\rangle=
\sum_{i=1}^{d}
\sqrt{\lambda_i}\,
|a_i\rangle_A
|b_i\rangle_B$,
with $\sum_{i=1}^{d}\lambda_i=1$. We have
\begin{eqnarray}
	\mathcal{E_G}(|\phi\rangle)
	=1-\frac{\displaystyle\sum_{i<j}|\lambda_i-\lambda_j|}{d-1}.
\end{eqnarray}

Denote
$D_{\mathcal G}=\sum_{i<j}
	(\sqrt{\lambda_i}+\sqrt{\lambda_j})
	(\sqrt{\lambda_i}-\sqrt{\lambda_j})$.
By the Cauchy--Schwarz inequality,
\begin{eqnarray}
	\left(\sum_k a_kb_k\right)^2
	\leq
	\left(\sum_k a_k^2\right)\left(\sum_k b_k^2\right),
\end{eqnarray}
it follows that
\begin{eqnarray}
	D_{\mathcal G}^2
	\leq
	\left[\sum_{i<j}
	(\sqrt{\lambda_i}+\sqrt{\lambda_j})^2
	\right]
	\left[\sum_{i<j}(\sqrt{\lambda_i}-\sqrt{\lambda_j})^2\right].
\end{eqnarray}
For the first factor, we have
\begin{eqnarray}
	&&\sum_{i<j}
(\sqrt{\lambda_i}+\sqrt{\lambda_j})^2\nonumber\\&&
=\sum_{i<j}\left(\lambda_i+\lambda_j+2\sqrt{\lambda_i\lambda_j}\right)\nonumber\\&&=\sum_{i<j}(\lambda_i+\lambda_j+2\sum_{i<j}\sqrt{\lambda_i\lambda_j}\nonumber\\
&&= d-1+2\sum_{i<j}\sqrt{\lambda_i\lambda_j},\label{factor1}
\end{eqnarray}
Similarly, for the second factor,
\begin{eqnarray}\label{factor2}
	\sum_{i<j}
	(\sqrt{\lambda_i}-\sqrt{\lambda_j})^2
	=(d-1)-2\sum_{i<j}\sqrt{\lambda_i\lambda_j}.
\end{eqnarray}

For the pure state $|\phi\rangle$, the trace norms of its partial transpose and its realigned matrix are given by
\begin{eqnarray}
	\|\rho^{T_A}\|_1=\|R(\rho)\|_1
	&=&
	\left(\sum_{i=1}^{d}\sqrt{\lambda_i}\right)^2\nonumber\\
	&=&
	\sum_{i=1}^{d}\lambda_i
	+2\sum_{i<j}\sqrt{\lambda_i\lambda_j}\nonumber\\
	&=&
	1+2\sum_{i<j}\sqrt{\lambda_i\lambda_j},
\end{eqnarray}
which yields
$2\sum_{i<j}\sqrt{\lambda_i\lambda_j}
	=\|\rho^{T_A}\|_1
-1.$
Substituting this identity into (\ref{factor1}) and (\ref{factor2}) we obtain 
\begin{eqnarray}
	\sum_{i<j}
	(\sqrt{\lambda_i}+\sqrt{\lambda_j})^2
	=(d-1)+(\|\rho^{T_A}\|_1
	-1)
\end{eqnarray}
and
\begin{eqnarray}
	\sum_{i<j}
	(\sqrt{\lambda_i}-\sqrt{\lambda_j})^2
	=(d-1)-(\|\rho^{T_A}\|_1
	-1).
\end{eqnarray}
Therefore,
$D_{\mathcal G}
	\leq
    \sqrt{(d-1)^2-(\|\rho^{T_A}\|_1-1)^2}$.

Using the identity
$\lambda_i-\lambda_j=(\sqrt{\lambda_i}+\sqrt{\lambda_j})(\sqrt{\lambda_i}-\sqrt{\lambda_j})$,
we have
$\mathcal{E_G}(|\phi\rangle)$ gives
\begin{eqnarray}
	\mathcal{E_G}(|\phi\rangle)
	&=&
	1-\frac{D_{\mathcal G}}{d-1}\nonumber\\
	&\geq&
	1-\frac{\sqrt{(d-1)^2-(\|\rho^{T_A}\|-1)^2}}{d-1}\nonumber\\
	&=&
    1-\sqrt{1-\left(\frac{\|\rho^{T_A}\|-1}{d-1}\right)^2}.
\end{eqnarray}
Thus,
\begin{eqnarray}
	\mathcal{E_G}(|\phi\rangle)
	\geq
	1-\sqrt{1-\left[\frac{\|\rho^{T_A}\|_1-1}{d-1}\right]^2}.
    \label{lower1}
\end{eqnarray}
By an analogous argument,
\begin{eqnarray}
	\mathcal{E_G}(|\phi\rangle)
	\geq
1-\sqrt{1-\left[\frac{\|R(\rho)\|_1-1}{d-1}\right]^2}.
\label{lower2}
\end{eqnarray}

We now extend this pure-state bound to general mixed bipartite states.
Define
\begin{eqnarray}
	f(x)=1-\sqrt{1-\left(\frac{x-1}{d-1}\right)^2}.
\end{eqnarray}
On the domain $1\leq x\leq d$, $f(x)$ is monotonically increasing and convex.

Let $\rho=\sum_k p_k|\phi_k\rangle\langle\phi_k|=\sum_k p_k\rho_k$ be an optimal pure-state decomposition such that
$\mathcal{E_G}(\rho)=\sum_k p_k \mathcal{E_G}(|\phi_k\rangle)$.
Denote 
$T_k=\|\rho_k^{T_A}\|_1=\|R(\rho_k)\|_1$ for each pure state $|\phi_k\rangle$.
From the pure-state lower bounds (\ref{lower1}) and (\ref{lower2}) established above, we have
$\mathcal{E_G}(|\phi_k\rangle) \geq f(T_k)$.
Hence,
\begin{eqnarray}
	\mathcal{E_G}(\rho)=\sum_k p_k \mathcal{E_G}(|\phi_k\rangle) \geq \sum_k p_k f(T_k).
\end{eqnarray}
Sincr $f(x)$ is convex, the Jensen's inequality yields
\begin{eqnarray}
	\sum_k p_k f(T_k) \geq f\left(\sum_k p_kT_k\right).
\end{eqnarray}
Consequently,
\begin{eqnarray}
	\mathcal{E_G}(\rho) \geq f\left(\sum_k p_kT_k\right).
\end{eqnarray}

On the other hand, note that the partial transposition is linear,
$\rho^{T_A}=\sum_k p_k\rho_k^{T_A}$.
By convexity of the trace norm, we get
\begin{eqnarray}
	\|\rho^{T_A}\|_1
	&=&
	\left\|\sum_k p_k\rho_k^{T_A}\right\|_1\nonumber\\
	&\leq&
	\sum_k p_k\|\rho_k^{T_A}\|_1\nonumber\\
	&=&
	\sum_k p_kT_k.
\end{eqnarray}
Likewise, one has
\begin{eqnarray}
	\|R(\rho)\|_1
    &=&
    \left\|R\left(\sum_k p_k\rho_k\right)\right\|_1\nonumber\\
    &=&
	\left\|\sum_k p_kR(\rho_k)\right\|_1\nonumber\\
	&\leq&
	\sum_k p_k\|R(\rho_k)\|_1\nonumber\\
	&=&
	\sum_k p_kT_k.
\end{eqnarray}
We therefore obtain
$	\sum_k p_kT_k
    \geq
	\max\left\{\|\rho^{T_A}\|_1,\|R(\rho)\|_1\right\}$.
Since $f(x)$ is monotonically increasing,
\begin{eqnarray}
	f\left(\sum_k p_kT_k\right)
	\geq
	f\left(\max\left\{\|\rho^{T_A}\|_1,\|R(\rho)\|_1\right\}\right).
\end{eqnarray}
Combining the inequalities above, we arrive at (\ref{th3}).
\end{proof}

To illustrate the tightness of the analytical lower bound, we perform a numerical test for two-qubit mixed states. Instead of directly sampling full-rank random density matrices, which tend to concentrate in the weakly entangled regime, we consider a physically motivated family of states that describes the degradation of maximal entanglement under noise.

\textbf{Example 3}. We consider the following convex combination of a maximally entangled Bell state and a random mixed state,
\begin{eqnarray}
\rho = q|\Phi^+\rangle\langle\Phi^+| + (1-q)\sigma, \quad 0 \leq q \leq 1,
\label{noisy_bell}
\end{eqnarray}
where $|\Phi^+\rangle = (|00\rangle + |11\rangle)/\sqrt{2}$ is a Bell state, $q$ is sampled uniformly from $[0,1]$, and $\sigma$ is a random mixed state obtained from a complex Ginibre matrix $X$ via $\sigma = \frac{XX^\dagger}{\operatorname{Tr}(XX^\dagger)}$.
The state describes the degradation of maximal entanglement under noise. When $q=1$, $\rho$ is the maximally entangled Bell state. As $q$ decreases, the random mixed state $\sigma$ gradually dominates, leading to the degradation of entanglement. When $q=0$, $\rho$ becomes a random mixed state, which is typically separable or weakly entangled. By uniformly sampling $q$ from $[0,1]$, we obtain a representative ensemble of states covering a broad range of entanglement from maximal to near-zero.

In the numerical simulation, $N=10^{4}$ random mixed states are generated. 
For each state $\rho$, the concurrence is computed using the Wootters' formula. Let $\lambda_i(\rho)$ $(i=1,2,3,4)$ denote the square roots of the eigenvalues of $\rho\widetilde{\rho}$, ordered non-increasingly, where $\widetilde{\rho} = (\sigma_y\otimes\sigma_y)\rho^*(\sigma_y\otimes\sigma_y)$.
The concurrence is then given by $C(\rho) = \max\left\{0, \lambda_1 - \lambda_2 - \lambda_3 - \lambda_4\right\}$. The analytic $\mathcal{E_G}(\rho)$ is then obtained from $C(\rho)$ by using Theorem 2.

On the other hand, for two-qubit states with $d=2$, the analytical lower bound given in (\ref{th3}) is
\begin{eqnarray}
\mathcal{E_G}^{\rm LB}(\rho) = 1 - \sqrt{1 - [M(\rho)-1]^2},
\label{lowerbound}
\end{eqnarray}
where
\begin{eqnarray}
M(\rho) = \max\left\{\|\rho^{T_A}\|_1, \|R(\rho)\|_1\right\}.
\label{M}
\end{eqnarray}

\begin{figure}[h]
	\centering
    \includegraphics[width=1.0\columnwidth]{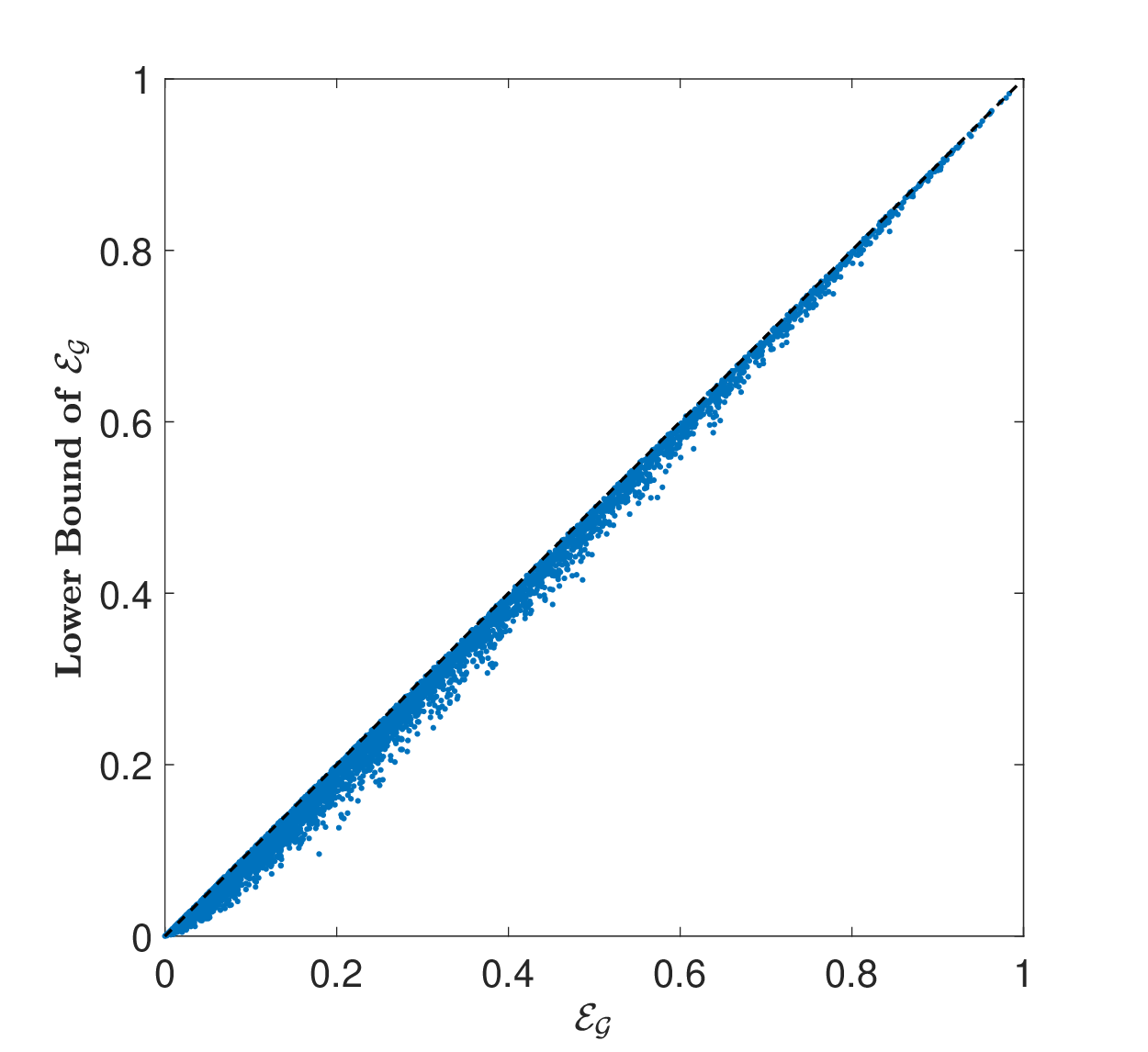}
	\caption{Comparison between the exact Gini-Uniformity entanglement ($\mathcal{E_G}$) and the analytical lower bound ($\mathcal{E_G}^{\mathrm{LB}}$) for noisy Bell states. The dashed diagonal line marks the equality $\mathcal{E_G}^{\rm LB}=\mathcal{E_G}$ and serves as a reference to assess the tightness of the proposed lower bound.}
	\label{tight}
 \end{figure}

Figure~\ref{tight} compares the exact Gini-Uniformity entanglement with its analytical lower bound for the generated mixed states. The dashed line corresponds to $\mathcal{E_G}^{\rm LB}=\mathcal{E_G}$. The accumulation of numerical points near this line illustrates the tightness of the proposed bound.

To further demonstrate the attainability of the lower bound, we give the following example.

\textbf{Example 4}. Consider the family of two-qubit Bell-diagonal states,
\begin{eqnarray}
\rho_{\mathrm{Bd}}=\sum_{\mu=1}^{4}p_{\mu}
|B_{\mu}\rangle\langle B_{\mu}|,
~~
p_{\mu}\geq 0,
~~
\sum_{\mu=1}^{4}p_{\mu}=1,
\label{Bd_state}
\end{eqnarray}
where
$\left\{|B_{\mu}\rangle\right\}_{\mu=1}^{4}=
\left\{|\Phi^{+}\rangle,|\Phi^{-}\rangle,|\phi^{+}\rangle,|\phi^{-}\rangle\right\}$
is the Bell basis, with
\begin{eqnarray*}
|\Phi^{\pm}\rangle=\frac{1}{\sqrt{2}}\left(
|00\rangle\pm|11\rangle\right),~~
|\phi^{\pm}\rangle=\frac{1}{\sqrt{2}}\left(|01\rangle\pm|10\rangle\right).
\end{eqnarray*}

Denote
$p_{\max}
=\max_{\mu}\left\{p_{\mu}\right\}$.
The concurrence of the two-qubit Bell-diagonal state reads
$C(\rho_{\mathrm{Bd}})=\max\left\{0,2p_{\max}-1\right\}$.
The eigenvalues of the partial transposed
$\rho_{\mathrm{Bd}}^{T_A}$ are
$\{\frac{1}{2}-p_1,
\frac{1}{2}-p_2,
\frac{1}{2}-p_3,
\frac{1}{2}-p_4$\}.
For an entangled Bell-diagonal state, $p_{\max}>1/2$. Hence, only the eigenvalue associated with
$p_{\max}$ is negative. Therefore,
$\left\|\rho_{\mathrm{Bd}}^{T_A}\right\|_1
=1+2\left(p_{\max}-\frac{1}{2}\right)
=2p_{\max}$, and
$\left\|\rho_{\mathrm{Bd}}^{T_A}\right\|_1-1=2p_{\max}-1=
C(\rho_{\mathrm{Bd}})$.

Moreover, within the entangled region of the Bell-diagonal family,
the realignment norm satisfies
$\left\|
R(\rho_{\mathrm{Bd}})
\right\|_1=2p_{\max}$.
Consequently, by the definition in Eq.~(\ref{M}),
\begin{eqnarray}
M(\rho_{\mathrm{Bd}})
=\max\left\{\left\|\rho_{\mathrm{Bd}}^{T_A}\right\|_1,\left\|
R(\rho_{\mathrm{Bd}})\right\|_1\right\}=
2p_{\max},
\end{eqnarray}
and hence
$M(\rho_{\mathrm{Bd}})-1
=C(\rho_{\mathrm{Bd}})$.
From (\ref{lowerbound}), we arrive at
\begin{eqnarray}
\mathcal{E_G}^{\mathrm{LB}}(\rho_{\mathrm{Bd}})
&=&
1-
\sqrt{
1-
\left[
M(\rho_{\mathrm{Bd}})-1\right]^2}
\nonumber\\
&=&
1-\sqrt{1-C^2(\rho_{\mathrm{Bd}})}.
\label{Bd_lower}
\end{eqnarray}

On the other hand, from Theorem 2 the exact Gini-Uniformity entanglement for this two-qubit state is
\begin{eqnarray}
\mathcal{E_G}(\rho_{\mathrm{Bd}})=1-
\sqrt{
1-C^2(\rho_{\mathrm{Bd}})
}.
\label{BD_exact}
\end{eqnarray}
It therefore follows that
$\mathcal{E_G}^{\mathrm{LB}}(\rho_{\mathrm{Bd}})
=\mathcal{E_G}(\rho_{\mathrm{Bd}})$.

For the separable regime with $p_{\max}\leq1/2$, one has
$C(\rho_{\mathrm{Bd}})=0$,
$\left\|
\rho_{\mathrm{Bd}}^{T_A}
\right\|_1=1$ and
$\left\|
R(\rho_{\mathrm{Bd}})
\right\|_1\leq1$,
which yields
$\mathcal{E_G}^{\mathrm{LB}}(\rho_{\mathrm{Bd}})=\mathcal{E_G}(\rho_{\mathrm{Bd}})=0$.

Thus, the proposed analytical lower bound is saturated over the entire family of two-qubit Bell-diagonal states, covering both entangled and separable cases. This result complements the numerical analysis for noisy Bell states in Example 3 and demonstrates that the lower bound provides an exact characterization of Gini-Uniformity entanglement for this physically relevant class of mixed states. In particular, the Werner states and depolarized Bell states appear as special cases within this family.

\section{Monogamy relation of $\mathcal{E_G}$ and its applications}
\label{Moe}
In this section, we investigate the monogamy relations
satisfied by  $\mathcal{E_G}$ for multi-qubit systems.

\begin{theorem}  
For any n-qubit quantum state \(\rho_{A B_1\cdots B_{n-1}}\), the Gini-Uniformity entanglement satisfies the following monogamy relation,
\begin{eqnarray}
	\mathcal{E_G}(\rho_{A|B_1\cdots B_{n-1}})\ge\mathcal{E_G}(\rho_{AB_1}) + \cdots +\mathcal{E_G}(\rho_{AB_{n-1}}),
\label{MOE}
\end{eqnarray}
where $\mathcal{E_G}(\rho_{AB_{j-1}})$ is the Gini-Uniformity entanglement of the reduced density operator $\varrho_{AB_{j-1}}$, $j=2,\ldots,n$. 
\end{theorem} 
    
\begin{proof}
Assume $\{p_i, |\phi_i\rangle\}$ is the optimal pure-state decomposition of $\mathcal{E_G}(\rho_{A|B_1\cdots B_{n-1}})$. By using the following monogamy relation satisfied by the squared concurrence \cite{MOE},
\begin{eqnarray}
C^2\left(|\phi\rangle_{A|B_1\cdots B_{n-1}}\right) \ge C^2(\rho_{AB_1}) + \dots + C^2(\rho_{AB_{n-1}}),
\label{c}
\end{eqnarray}
and the functional relation between $\mathcal{E_G}$ and concurrence for two-qubit states, we obtain
	\begin{eqnarray*}
		&&\nonumber {\mathcal{E_G}}(\rho_{A|B_1\cdots B_{n-1}})\\
		\nonumber&&= \sum_i p_i  \mathcal{E_G}(|\phi_i\rangle_{A|B_1\cdots B_{n-1}}) \\
		\nonumber&&= \sum_i p_i h\big( C(|\phi_i\rangle_{A|B_1\cdots B_{n-1}}) \big) \\
		\nonumber&& \ge h\bigg( \sum_i p_i  C(|\phi_i\rangle_{A|B_1\cdots B_{n-1}}) \bigg) \\
		\nonumber&&\ge h\big( C(\rho_{A|B_1\cdots B_{n-1}}) \big) \\
		\nonumber&&= h\Big( \sqrt{C^2(\rho_{A|B_1\cdots B_{n-1}})} \Big) \\
		\nonumber&&\ge h\Big( \sqrt{C^2(\rho_{A|B_1}) +  \cdots + C^2(\rho_{A|B_{n-1}})} \Big) \\
		\nonumber&&\ge h\big( C(\rho_{AB_1}) \big) + \cdots + h\big( C(\rho_{AB_{n-1}}) \big) \\
		&&= {\mathcal{E_G}}(\rho_{AB_1}) + {\mathcal{E_G}}(\rho_{AB_2}) + \cdots + {\mathcal{E_G}}(\rho_{AB_{n-1}}),
	\end{eqnarray*}
where the first inequality follows from the convexity of $h(x)$, the second inequality is due to the definition of $C(\rho_{AB})$ and the monotonicity of $h(x)$, 
the third inequality is from (\eqref{c}) and the monotonicity of $h(x)$, the fourth inequality is from (\ref{GC1}) and that $F(x,y) = h\left(\sqrt{x^2+y^2}\right) - h(x) - h(y)\ge 0$ on the region $R=\{(x,y)\mid 0\le x,\, 0\le y,\, x^2+y^2\le 1\}$, with the equality attained when $xy=0$ (See Appendix \ref{AppendixC}).
\end{proof}

In the multi‑qubit monogamy relations, all the reduced two-qubit states are of Schmidt-rank 2. Hence, our monogamy inequality (\ref{MOE}) realizes the monogamy relations satisfied by the geometric measure of entanglement ~\cite{Gao2020Monogamy} under constant rescaling. 
For a tripartite system, the monogamy relation
describes a constraint on the distribution of entanglement between system $A$ and the bipartite subsystem $BC$ ($A|BC$) over the pairwise correlations $A|B$ and $A|C$. The residual entanglement is defined to be 
$$
\tau_{\mathcal{E_G}}=\mathcal{E_G}(A|BC)-\mathcal{E_G}(AB)-\mathcal{E_G}(AC),
$$ 
which corresponds to the multipartite entanglement that cannot be captured solely by pairwise bipartite correlations. A distinctive feature of our monogamy relation (\ref{MOE}) is that, different from (\ref{c}) satisfied by the squared concurrence, $\mathcal{E_G}$ itself satisfies the monogamy relation. The entanglement of formation and $G_{q/\omega}$-concurrence neither admit such monogamy relation by themselves \cite{Bai2014,Gq,Gw}.

Based on the monogamy inequality (\ref{MOE}), we can construct multipartite  entanglement indicator for $n$-qubit pure state $|\psi\rangle_{A_1|A_2 \ldots A_n}$ as
\begin{equation}
\tau_{\mathcal{E_G}}\bigl(|\psi\rangle_{A_1|A_2 \ldots A_n}\bigr) 
= \mathcal{E_G}\bigl(|\psi\rangle_{A_1|A_2 \ldots A_n}\bigr) 
- \sum_{j=2}^{n} \mathcal{E_G}\bigl(\rho_{A_1 A_j}\bigr).
\end{equation}
The conventional concurrence based tangle is known to vanish for $n$-qubit $W$ states, failing to reveal the entanglement of $W$ states. We show below that our $\mathcal{E_G}$ based indicator remains effective in detecting the entanglement.

\textbf{Example 5}. Consider the $n$-qubit $W$ state,
\begin{equation}
|W_n\rangle_{A_1\cdots A_n} = \frac{|10\cdots0\rangle + |01\cdots0\rangle + \cdots + |00\cdots1\rangle}{\sqrt{n}}.
\label{eq:W_n_state}
\end{equation}
The concurrence between subsystem $A_1$ and the remaining $(n-1)$ qubits is $C(|W_n\rangle_{A_1|A_2\cdots A_{n}}) = \frac{2\sqrt{n-1}}{n}$, while the concurrence for any bipartite reduced state is $C(\rho_{A_1A_j}) ={2}/{n}$ for $j = 2, \dots, n$. The $n$-tangle is calculated as $\tau_C(|W_n\rangle_{A_1|A_2\cdots A_{n}})=0$, namely, the tangle fails to detect the entanglement of $n$-qubit W state. However, from Eqs.(\ref{EG}) and (\ref{GC1}) we obtain
\begin{eqnarray}
\mathcal{E_G}(|W_n\rangle_{A_1|A_2\cdots A_{n}})
&=& h\bigl(C(|W_n\rangle_{A_1|A_2\cdots A_{n}})\bigr) \nonumber \\
&=& 1 - \sqrt{1 - \frac{4(n-1)}{n^2}} \nonumber \\
&=& \frac{2}{n}.
\label{eq:EG_W_n}
\end{eqnarray}
Similarly, for the reduced states we obtain 
\begin{eqnarray}
\mathcal{E_G}(\rho_{A_1A_j})
&=& h\bigl(C(\rho_{A_1A_j})\bigr) \nonumber \\
&=& 1 - \sqrt{1 - \frac{4}{n^2}}.
\label{eq:EG_reduced}
\end{eqnarray}
Consequently, the monogamy indicator for the $n$-qubit $W$ state reads
\begin{eqnarray}
\tau_{\mathcal{E_G}}(|W_n\rangle_{A_1\cdots A_n})
&=& \mathcal{E_G}(|W_n\rangle_{A_1|A_2\cdots A_{n}}) - \sum_{j=2}^{n} \mathcal{E_G}(\rho_{A_1A_j}) \nonumber \\
&=& \frac{2}{n} - (n-1) \left(1 - \sqrt{1 - \frac{4}{n^2}}\right).
\label{eq:tau_EG_W}
\end{eqnarray}
Therefore, the $\mathcal{E_G}$ based indicator detects the residual entanglement of the $n$-qubit $W$ state, see numerical evaluations provided in Appendix~\ref{appendix1}. 

\section{Conclusion}
In this work, we have proposed the Gini-Uniformity entanglement \(\mathcal{E_G}\), a bipartite entanglement quantifier built from the Schmidt uniformity. For two-qubit systems, we have proven that \(\mathcal{E_G}\) admits a closed-form expression and is a monotonic function of the concurrence. We have further derived an analytical lower bound for \(\mathcal{E_G}\) via the positive partial-transpose and realignment criteria. This bound is tight for all two-qubit Bell-diagonal states and is supported  on noisy Bell states by numerical tests. We have also shown that \(\mathcal{E_G}\) obeys entanglement monogamy relations with features distinct from those of concurrence and entanglement of formation. As an application, we have constructed multipartite entanglement indicators and verified their effectiveness in detecting genuine tripartite entanglement. Our results provide a computable and geometrical framework for characterizing bipartite and multipartite entanglements.

\section*{Acknowledgments}
This work was supported by the National Natural Science Foundation of China (Nos.12405024, 62671521),  the Sichuan Science and Technology Program (Grants No.2026QYTQ0002),  Fundamental Research Funds for the Central Universities (No. 2682025CX034).

\appendix

\section{Monotonicity under deterministic LOCC}
\label{schurconcave}
\begin{property}
    If a state $|\varphi\rangle$ can be transformed to $|\phi\rangle$
under LOCC, then $\mathcal{E_G}(|\phi\rangle_{AB})\le \mathcal{E_G}(|\varphi\rangle_{AB}) $.
\end{property} 
\begin{proof} A state $|\varphi\rangle$ can be transformed to state $|\phi\rangle$ under LOCC if and only if the vector $\vec{\lambda}_\phi$ majorizes $\vec{\lambda}_\varphi$ \cite{Nielsen2001}, $\vec{\lambda}_\varphi \prec \vec{\lambda}_\phi$, where $\vec{\lambda}_\varphi$ ($\vec{\lambda}_\phi$) is the Schmidt vector given by the Schmidt coefficients of the state $|\varphi\rangle$ ($|\phi\rangle$) arranged in non-increasing order. 

It is shown in \cite{1979} that if any function $f:\mathbb{R}^d \to \mathbb{R}$ is symmetric and all the first partial derivatives exist, then $f$ is Schur concave if and only if
\begin{equation}
(x_i - x_j)\left(\frac{\partial f}{\partial x_i} - \frac{\partial f}{\partial x_j}\right) \le 0 \quad \forall \vec{x}\,\in \mathbb{R}^d
\end{equation}
for all $1 \le i \neq j \le d$.  
Arrange the Schmidt coefficients of the state $|\varphi\rangle$ in non-increasing order,
$\lambda_1 \ge \lambda_2 \ge \cdots \ge \lambda_d$. Then $\mathcal{E_G}$ can be written as
		\begin{eqnarray}
		\mathcal{E_G}(|\varphi\rangle) = 1 - \frac{\sum_{i<j} (\lambda_i - \lambda_j)}{d-1}.
	\end{eqnarray}
Owing to $D_{\mathcal G} = \sum_{i<j} (\lambda_i - \lambda_j)$. To prove that $\mathcal{E_G}$ is a Schur-concave function, it is equivalent to proving that $S$ is a Schur-convex function. 

$\sum_{i<j} (\lambda_i - \lambda_j) = (d+1)-2\sum^d_{i=1}i\lambda_i$ (see (\ref{concave1})) implies that
\begin{eqnarray}
(\lambda_i - \lambda_j)\left( \frac{\partial {D_{\mathcal G}}}{\partial \lambda_i} - \frac{\partial {D_{\mathcal G}}}{\partial \lambda_j} \right)= 2(\lambda_i - \lambda_j){(j-i)},
\end{eqnarray}
		for $i \le j$ and $\lambda_i \ge \lambda_j$. Hence, we obtain $(\lambda_i - \lambda_j)\left(\frac{\partial {D_{\mathcal G}}}{\partial \lambda_i} - \frac{\partial {D_{\mathcal G}}}{\partial \lambda_j}\right)\ge 0$, that is, $D_{\mathcal G}$ is Schur-convex, and $\mathcal{E_G}$ is Schur-concave. This means that $\vec{\lambda}(|\varphi\rangle_{AB}) \prec \vec{\lambda}(|\phi\rangle_{AB})$ implies $\mathcal{E_G}(|\phi\rangle_{AB})\le \mathcal{E_G}(|\varphi\rangle_{AB})$.
\end{proof}

\section{The non-negativity of the Gini-Uniformity $\mathcal{E_G}(\rho_{AB})$}
\label{non}
\begin{proposition}
  For any bipartite quantum state $\rho_{AB}$, the Gini-Uniformity entanglement satisfies $\mathcal{E_G}(\rho_{AB})\ge 0$, with equality if and only if  $\rho_{AB}$ is a separable state.
   
\end{proposition}

\begin{proof}

Without loss of generality, we sort the Schmidt coefficients of the pure state $|\phi\rangle_{AB}$ in non-increasing order: \(\lambda_1 \ge \lambda_2 \ge \dots \ge \lambda_d\). As derived previously in Eq.~\eqref{concave1},
\begin{equation}
\sum_{i<j} |\lambda_i - \lambda_j|
= d+1 - 2\sum_{i=1}^d i\lambda_i.
\label{eqconvex}
\end{equation}
For an entangled pure state, at least two Schmidt coefficients are non-zero, the maximal value of 1 is attained when all Schmidt coefficients are equal, i.e., $\lambda_i = 1/d$, corresponding to a maximally entangled state.  Consequently, we have $\sum_{i<j} |\lambda_i - \lambda_j| < d-1$, which implies that $\mathcal{E_G}(|\phi\rangle_{AB})>0$ for entangled pure state $|\phi\rangle_{AB}$, it follows that $\mathcal{E_G}(\rho_{AB})>0$ for any entangled state $\rho_{AB}$.

If a pure state $|\phi\rangle_{AB}$ is separable, there is only one non-zero Schmidt coefficients, then $\lambda_1=1$ and $\mathcal{E_G}(|\phi\rangle_{AB})=0$. For any separable mixed state $\rho_{AB}$ with a pure-state decomposition $\{p_i, |\phi_i\rangle_{AB}\}$, from the convexity of $\mathcal{E_G}$, $\mathcal{E_G}(\rho_{AB}) \le \sum_i p_i \mathcal{E_G}(|\phi_i\rangle_{AB})=0$, where the equality holds because each $|\phi_i\rangle_{AB}$ is separable. Combined with the non-negativity of $\mathcal{E_G}$, it yields $\mathcal{E_G}(\rho_{AB})=0$. Conversely, if $\mathcal{E_G}(\rho_{AB})=0$, by definition of the Gini-Uniformity measure, $\mathcal{E_G}(|\phi_i\rangle_{AB}) = 0$ for every $i$ in the optimal decomposition. This implies that each $|\phi_i\rangle_{AB}$ is separable. Therefore, $\rho_{AB}$ is separable. In summary, we have proved that $\mathcal{E_G}(\rho_{AB})=0$ if and only if $\rho_{AB}$ is separable, and $\mathcal{E_G}(\rho_{AB}) > 0$ for all entangled states.
\end{proof}

\section {The non-negativity of $F(x,y)$ }
\label{AppendixC}
\begin{property}
Let $h(x)=1-\sqrt{1-x^2}$ for $0\leq x\leq 1$, and define
\begin{equation}\label{eq:F}
F(x,y)=h\!\bigl(\sqrt{x^2+y^2}\,\bigr)-h(x)-h(y).
\end{equation}
Then $F(x,y)\geq 0$ on the region $R=\{(x,y)\mid 0\leq x,0\leq y,\,x^2+y^2\leq 1\}$, with the equality if and only if $xy=0$.
\end{property}
\begin{proof}
Substituting $h(x)=1-\sqrt{1-x^2}$ into Eq.~(\ref{eq:F}) yields the form
\begin{equation}\label{eq:F-explicit}
F(x,y)=\sqrt{1-x^2}+\sqrt{1-y^2}-\sqrt{1-x^2-y^2}-1.
\end{equation}

If $x=0$, from Eq.~(\ref{eq:F-explicit}) we get
\begin{eqnarray}
F(0,y)=1+\sqrt{1-y^2}-\sqrt{1-y^2}-1=0.
\end{eqnarray}
By the symmetry $F(x,y)=F(y,x)$, we have $F(x,0)=0$. Thus
$F(x,y)=0$ whenever $xy=0$. 

The  first-order partial  derivative is computed as
\begin{eqnarray}
\frac{\partial F}{\partial x}
= x\left(\frac{1}{\sqrt{1-x^2-y^2}}-\frac{1}{\sqrt{1-x^2}}\right).
\end{eqnarray}
Since $y>0$ implies $\sqrt{1-x^2-y^2}<\sqrt{1-x^2}$, the term in parentheses is positive; hence $\frac{\partial F}{\partial x}>0 \quad (x>0)$. By symmetry, $\partial F/\partial y>0$ for $y>0$. Therefore, $F$ is strictly increasing with respect to both variables in the interior of the region. Combining this with the boundary value $F(0,y)=F(x,0)=0$, we obtain $F(x,y)>0$ for all $x>0,\,y>0$. Thus, we conclude that $F(x,y)\geq 0$ on $R$, and $F(x,y)=0$ if and only if $xy=0$.
\end{proof}

\section{The non-negativity of the function $\tau_{\mathcal{E_G}}(n)$}
\label{appendix1}

Let 
\begin{equation}
\tau_{\mathcal{E_G}}(x) = \frac{2}{x}-(x-1)(1 - \sqrt{1-\frac{4}{x^2}}).
\end{equation} 
Using the expansion
\begin{equation}
\sqrt{1-\frac{4}{x^2}} = (1-\frac{4}{x^2})^{\frac{1}{2}} = 1 - \frac{2}{x^2} + o(x^{-2}),
\end{equation}
we obtain
\begin{equation}
1-\sqrt{1-\frac{4}{x^2}}
= \frac{2}{x^2} + o(x^{-2}).
\end{equation}

Therefore, the original expression becomes
\begin{align}
\nonumber
\tau_{\mathcal{E_G}}(x) 
&= \frac{2}{x}-(x-1)\cdot \left(\frac{2}{x^2}+o\left(\frac{1}{x^2}\right)\right) \\
\nonumber
&= \frac{2}{x}-\frac{2(x-1)}{x^2}+o\left(\frac{1}{x}\right) \\
\nonumber
&= \frac{2}{x}-\frac{2}{x}+\frac{2}{x^2}+o\left(\frac{1}{x}\right) \\
&= \frac{2}{x^2} + o\left(\frac{1}{x}\right).
\end{align}
Hence, $\lim_{x \to +\infty} \tau_{\mathcal{E_G}}(x) = 0$. 

\begin{figure}[H]
\centering
\includegraphics[width=1.0\columnwidth]{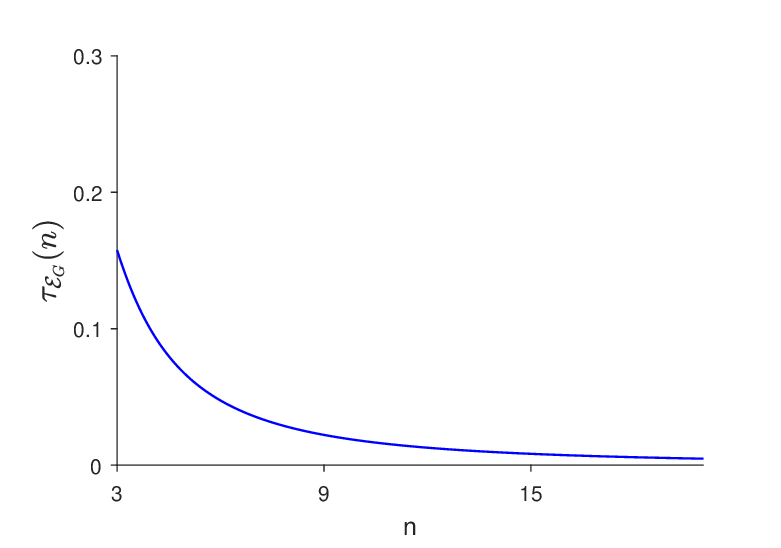}
\caption{The indicator $\tau_{\mathcal{E_G}}(n)$ as a function of the number of qubits $n$. }
\label{fig:non-negativity}
\end{figure}

To establish the non-negativity of $\tau_{\mathcal{E_G}}(|W_n\rangle_{A_1\cdots A_n})$, note that for any finite $x \geq 2$,
\begin{equation}
\tau_{\mathcal{E_G}}(x) = \frac{2}{x}-(x-1)\cdot \left(1 - \sqrt{1-\frac{4}{x^2}}\right) \geq 0,
\end{equation}
since $1 - \sqrt{1-\frac{4}{x^2}} \leq \frac{2}{x(x-1)}$ for all $x \geq 2$. Therefore, we get
\begin{equation}
\tau_{\mathcal{E_G}}(|W_n\rangle_{A_1\cdots A_n}) \geq 0.
\end{equation}
As shown in Fig.~\ref{fig:non-negativity}, the indicator $\tau_{\mathcal{E_G}}(n)$ is non-negative for all $n \geq 3$.

\end{document}